# Transport properties in one-dimensional p-wave Fermi gases[*]

YIN Xiangguo[1,2,3,†]   SU Yingdan[1,2]

[1] *Institute of Theoretical Physics, Shanxi University, Taiyuan 030006, China*
[2] *State Key Laboratory of Quantum Optics Technologies and Devices, Shanxi University, Taiyuan 030006, China*
[3] *Collaborative Innovation Center of Extreme Optics, Shanxi University, Taiyuan 030006, China*

## Abstract

Transport in nonergodic dynamics is a fundamental topic in quantum many-body physics. Integrable systems, due to their infinite number of conserved quantities, exhibit unique ballistic transport properties. In this work, we systematically investigate an integrable model of cold atomic gases—the one-dimensional attractive p-wave Fermi gas. Although the theoretical description of this model has been extensively studied, its ballistic transport properties have not yet been fully elucidated. Within the framework of thermodynamic Bethe ansatz equations and generalized hydrodynamics, we derive an expression for the Drude weight that characterizes ballistic transport and establish a universal relation linking it to basic thermodynamic quantities such as particle number density, energy density, and entropy. This relation holds in all integrable systems satisfying Galilean invariance. Under equilibrium conditions and for weak interactions, we obtain the low-temperature thermodynamic quantities and the Drude weight via Sommerfeld expansion, and further explore the dependence of the Drude weight on both interaction strength and temperature. For non-equilibrium states, we analyze the evolution under three protocols—tilted potential, local chemical potential difference, and local temperature difference—all governed by the GHD equations. Numerical calculations of the transport coefficients in steady states agree perfectly with the results obtained from integral expressions, further validating the reliability of the theoretical framework. Furthermore, using the polylogarithm function, we derive a universal scaling equation for the transport coefficients. It is found that the transport coefficients exhibit clear scaling behavior near the quantum critical point of the transition from the vacuum state to a finite-density Fermi state, and their temperature dependence is consistent with the universality class characterized by dynamical exponent $z = 2$ and correlation length exponent $\nu = 1/2$, thereby confirming the self-consistency of the theory. This work not only provides a systematic theoretical framework for understanding ballistic transport in one-dimensional p-wave Fermi gases but also deepens the general understanding of transport properties in one-dimensional quantum continuum integrable systems.

**DOI** 10.7498/aps.75.20260202   **CSTR** 32037.14.aps.75.20260202

**Funding** This work was supported by the National Natural Science Foundation of China (Grant No. 12461160324) and the Research Foundation for Basic Research of Shanxi Province, China (Grant No. 202103021224033).

[†] **Corresponding author** yinxiangguo@sxu.edu.cn

# 1 Introduction

Quantum many-body physics constitutes a fundamental topic in condensed matter physics. The behavior of such systems is intrinsically linked to the quantum statistics of their constituents[1] and has been extensively explored on ultracold atom experimental platforms[2–5]. One-dimensional quantum gases serve as a key model for understanding many-body physical systems. Researchers can precisely control the interaction strength between atoms using magnetic fields via Feshbach resonance techniques[6,7]. This capability enables the experimental preparation and study of one-dimensional quantum gases under strong transverse confinement[8].

In one-dimensional quantum many-body systems, integrable systems[9–13] admit exact solutions through methods such as the Bethe ansatz (BA)[14–17]. For instance, exact solutions have been achieved for the attractive Gaudin-Yang model[18], single-spin-flip Fermi gases[19], and highly polarized Fermi gases[20]. These systems possess infinitely many conserved quantities that strongly constrain their dynamical evolution. Consequently, generalized hydrodynamics (GHD) was proposed as a novel theoretical framework[21–23]. GHD provides theoretical tools for studying the non-equilibrium evolution of such systems on macroscopic scales and has been validated in various theoretical and experimental studies[24,25]. Furthermore, integrable systems represent a special class of non-ergodic systems with unique transport behaviors. Their dynamics are dominated by long-lived quasiparticles, exhibiting dissipationless ballistic transport characterized by the Drude weight (DW)[26–28]. In 1957, Kubo[29] proposed linear response theory, establishing a theoretical foundation for investigating transport behaviors in quantum many-body systems. With the development of GHD theory, significant progress has been made in studying transport in integrable systems. Examples include the exact calculation of spin diffusion coefficients in XXZ spin chains[30], thermal transport analysis in one-dimensional Fermi gases[31], analytical derivation of DW in the Hubbard model[32], and transport studies of two-component Bose gases under temperature gradients[33]. Recently, Chandak et al.[34] performed an exact BA solution for one-dimensional Bose-Fermi mixtures. They demonstrated that, due to Galilean invariance, the DW reflecting the particle current response to chemical potential is proportional to the ratio of particle number density to mass. Additionally, Göhmann et al.[35] noted that this relationship also holds in non-relativistic gases based on Galilean invariance and applied it to the Lieb-Liniger Bose gas. This relationship remains valid even in electron-electron interaction systems that lack integrability but satisfy Galilean invariance[36].

The one-dimensional p-wave Fermi gas is an important integrable model in cold atom gases. This system can be realized by applying strong transverse confinement to a cloud of fermionic atoms[37]. For p-wave Fermi gases, the Pauli exclusion principle forbids s-wave ($l = 0$) collisions. Therefore, the dominant interactions occur through p-wave ($l = 1$) collisions, where $l$ denotes the orbital angular momentum[38]. Such p-wave interactions have attracted considerable attention in both theoretical and experimental research. Theoretically, Imambekov et al.[39] previously used the BA method to rigorously solve the one-dimensional attractive p-wave Fermi gas model. They revealed its exotic super-fermionic Tonks-Girardeau (super-fTG) phase. Experimentally, Venu et al.[1] first observed and coherently manipulated elastic unitary p-wave interactions between fermions in an optical lattice. However, the ballistic transport properties of this system have not been systematically elucidated. Investigating its transport behavior helps reveal the unique effects of p-wave interactions and provides an important testing platform for GHD theory.

This paper primarily investigates the transport properties of one-dimensional p-wave Fermi gas systems. We first derive the expression for the DW based on the BA method and GHD theory. We explore transport properties in equilibrium states and derive analytical results for weak interactions at low and finite temperatures. Furthermore, we analyze the dynamical evolution processes under three types of non-equilibrium driving: tilted potentials, local chemical potential differences, and local temperature differences. The structure of this paper is organized as follows: Section 2 introduces the theoretical model of the one-dimensional p-wave Fermi gas. It derives the BA equations for the quasi-momenta, presents the thermodynamic Bethe ansatz (TBA) equations in the thermodynamic limit, and briefly introduces the GHD equations. Section 3 investigates the transport properties of this model in equilibrium states, calculating the DW in the weak interaction regime at low and finite temperatures. Section 4 details the transport processes under three typical non-equilibrium protocols: tilted potentials, local chemical potential differences, and local temperature differences. It provides corresponding numerical results and analyses, comparing them with the DW in equilibrium states. Section 5 analyzes the scaling behavior of the DW near the quantum critical point. Finally, Section 6 summarizes the research findings of the entire paper.

# 2 One-dimensional p-wave Fermi gas model

This paper focuses on a model of spinless Fermi gases with one-dimensional p-wave interactions. Interactions between particles induce scattering processes and directly regulate the macroscopic physical properties of the system. Therefore, phase shifts and scattering amplitudes can precisely characterize the scattering behavior between particles[39]. Considering that scattering is accompanied by significant three-body losses, an effective range parameter must be included in the scattering amplitude to correctly characterize the low-energy scattering properties of p-wave gases[40]. The phase shift $\delta_{\mathrm{p}}(k)$ [41] for three-dimensional p-wave scattering satisfies $k^3 \cot \delta_{\mathrm{p}}(k) = -1/\omega - \alpha k^2 + O(k^4)$, where $k$ is the relative momentum of the colliding atoms, $\omega$ is the scattering volume, and $\alpha$ is the effective range. The scattering amplitude[42] for quasi-one-dimensional p-wave Fermi gases under low energy and strong confinement by a transverse harmonic potential is

$$f_{\mathrm{p}}^{\mathrm{odd}} = -\mathrm{i}k(1/l_{\mathrm{p}} + \mathrm{i}k + \xi_{\mathrm{p}}k^2)^{-1}, \tag{1}$$

Here, $l_{\mathrm{p}}$ denotes the one-dimensional p-wave scattering length, and $\xi_{\mathrm{p}}$ represents the one-dimensional p-wave effective range. Together, these parameters determine the correlation properties of the system. Their relationships with the three-dimensional scattering volume $\omega$ and the effective range $\alpha$ are given by $l_{\mathrm{p}} = 3a_{\perp}[a_{\perp}^3/\omega - 3\sqrt{2}\zeta(-1/2)]^{-1}$ and $\xi_{\mathrm{p}} = \alpha a_{\perp}^2/3 > 0$. The term $a_{\perp} = \sqrt{\hbar/(m\omega_{\perp})}$ is the characteristic length of the transverse harmonic potential, where $m$ is the fermion mass, $\omega_{\perp}$ is the frequency of the transverse harmonic potential, and $\zeta(s)$ is the Riemann zeta function. To facilitate analysis, we nondimensionalize the scattering length $l_{\mathrm{p}}$ and the effective range $\xi_{\mathrm{p}}$ by defining $\gamma_1 = 1/(|l_{\mathrm{p}}|\eta)$ and $\gamma_2 = 1/(\xi_{\mathrm{p}}\eta)$, where $\eta$ is the particle number density. The total system energy $E_{\mathrm{total}}$ is given by the following expression:

$$E_{\mathrm{total}}/L = e(\gamma_1,\gamma_2)(\hbar\eta)^2/(2m), \tag{2}$$

Here, $e(\gamma_1,\gamma_2)$ denotes the dimensionless energy density, $L$ represents the system length, and $\hbar$ is the reduced Planck constant.

Figure 1 presents the energy density map within the interaction parameter space, derived from Eq. (2). We first consider the limit where $\gamma_2 \to \infty$. In this regime, the effective range $\xi_{\mathrm{p}} \to 0$, and the system maps to the dual form of the Bose Lieb-Liniger model, known as the Cheon-Shigehara (CS) model[39]. This model retains only interaction effects dominated by the scattering length. Within the core framework of the CS model, the system exhibits distinct physical properties under two limits of $\gamma_1$. When $\gamma_1$ is large, the scattering length $l_{\mathrm{p}} \to 0$. Interactions between fermions become extremely weak, corresponding to the red region in the figure. The thermodynamic properties in this region are equivalent to those of strongly interacting bosons. Conversely, when $\gamma_1$ is small, the scattering length $l_{\mathrm{p}} \to \infty$. The fermionic system enters a strongly correlated regime and can be mapped to weakly interacting bosons, forming a fermionic Tonks-Girardeau (fTG) gas. We further consider the case where $\gamma_2 \ll 1$, in which the effective range cannot be neglected. When $\gamma_1$ is not excessively large, meaning $\gamma_1$ and $\gamma_2$ satisfy

$$\text{Max}(\gamma_2, \frac{\gamma_1\gamma_2}{4\pi^2}) \lesssim 1. \tag{3}$$

At this point, the system resides in the strongly correlated regime, with its energy approaching zero. This stage is termed super-fTG, corresponding to the dark blue region in the figure.

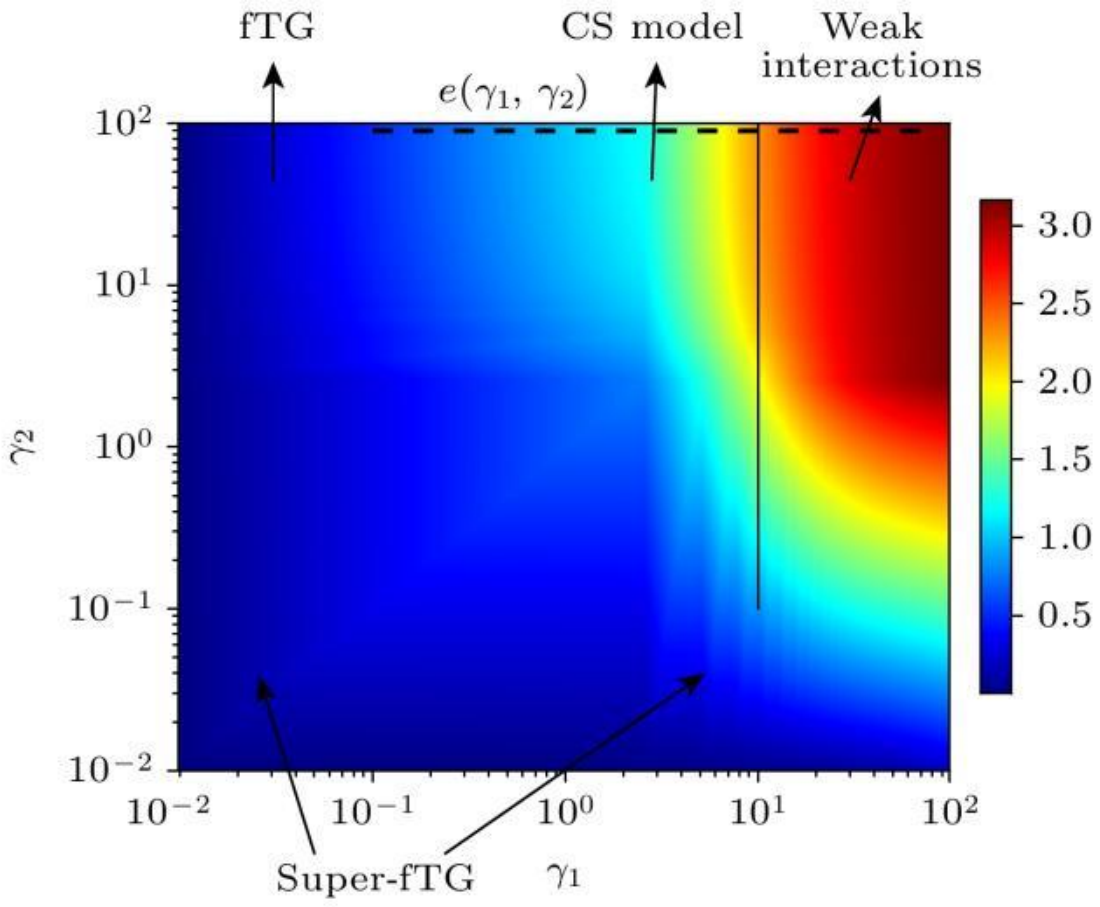

**Fig. 1.** Energy density plot in the interaction parameter space. Arrows indicate the regions of weakly interacting fermions, CS model, fTG gas, and super-fTG region. The black dashed line represents the region $\gamma_2 \to \infty$, $\gamma_1 = 10^{-1}$–$10^2$, and the black solid line represents the region $\gamma_1 = 10$, $\gamma_2 = 10^{-1}$–$10^2$, corresponding to the areas of Fig. 2 and Fig. 3 below, respectively.

## 2.1 Bethe ansatz

From the scattering amplitude in Eq. (1), the wave function $\psi(\overrightarrow{\mathbf{x}})$ satisfies the interaction boundary conditions between particles as follows

$$\lim_{x \equiv x_j - x_i \to 0^+} (1/l_{\text{p}} + \partial_x - \xi_{\text{p}} \partial_x^2)\psi(\overrightarrow{x}) = 0, \tag{4}$$

Here, $\overrightarrow{\mathbf{x}} = x_1, \cdots, x_N$ denotes the coordinates of $N$ fermions. Combining this boundary condition with periodic boundary conditions and the exchange antisymmetry of fermions, we obtain the following BA equations for the quasi-momenta $\lambda_1, \lambda_2, \cdots, \lambda_N$[42,43]:

$$\exp(\text{i}\lambda_i L) = \prod_{j=1}^{N} S(\lambda_i - \lambda_j), \quad i = 1,2,\cdots,N, \tag{5}$$

where i denotes the imaginary unit, and the scattering matrix is given by $S(x) = \frac{\xi_{\text{p}}x^2+1/l_{\text{p}}+\text{i}x}{\xi_{\text{p}}x^2+1/l_{\text{p}}-\text{i}x}$. The total energy eigenvalue is $E_{\text{total}} = \frac{\hbar^2}{2m}\sum_{i=1}^{N} \lambda_i^2$. This study focuses exclusively on attractive interactions (i.e., $l_{\text{p}} < 0$, $\xi_{\text{p}} \geqslant 0$).

In the thermodynamic limit ($N \to \infty$, $L \to \infty$, with $N/L$ remaining finite), finite temperature excites particles from low-energy states to higher-energy states, thereby leaving holes in the low-energy region. In this regime, the quasi-momentum of the system can be described by a continuous distribution function, and the BA equation (5) transforms into an integral form, namely

$$2\pi[\rho(\lambda) + \rho_{\text{h}}(\lambda)] = 1 + \int_{-\infty}^{\infty} K(\lambda - k)\rho(k)\,\text{d}k, \tag{6}$$

Here, $\rho(\lambda)$ and $\rho_{\mathrm{h}}(\lambda)$ denote the quasimomentum distribution function and the hole distribution function of particles, respectively. The integral kernel is given by

$$K(\lambda) = \frac{2|l_{\mathrm{p}}|(1 + |l_{\mathrm{p}}|\xi_{\mathrm{p}}\lambda^2)}{(1 - |l_{\mathrm{p}}|\xi_{\mathrm{p}}\lambda^2)^2 + l_{\mathrm{p}}^2\lambda^2}. \tag{7}$$

The expectation values of physical observables are fully determined by the quasi-momentum distribution function. For instance, the expressions for particle number density $\eta$, energy density $e$, and entropy $S$ are given by

$$\eta = \frac{N}{L} = \int_{-\infty}^{\infty} \rho(\lambda)\,\mathrm{d}\lambda, \tag{8}$$

$$e = \frac{E_{\mathrm{total}}}{L} = \frac{\hbar^2}{2m}\int_{-\infty}^{\infty} \lambda^2 \rho(\lambda)\,\mathrm{d}\lambda, \tag{9}$$

$$S = L\int_{-\infty}^{\infty} \mathrm{d}\lambda\,[(\rho + \rho_{\mathrm{h}})\ln(\rho + \rho_{\mathrm{h}}) - \rho\ln\rho - \rho_{\mathrm{h}}\ln\rho_{\mathrm{h}}]. \tag{10}$$

Additionally, the effective energy density in the grand canonical ensemble is defined as $\tilde{e} = e - \mu\eta$, where $\mu$ denotes the chemical potential.

Thermodynamic equilibrium requires maximizing the system entropy under constraints of particle number and energy conservation. This condition is expressed as $\delta G = \delta(E_{\mathrm{total}} - TS - \mu N) = 0$, where $G$ represents the Gibbs free energy and $T$ indicates the system temperature. Applying this variational condition yields a set of coupled nonlinear integral equations, known as the TBA equations for the equilibrium state:

$$\epsilon(\lambda) = \frac{\hbar^2}{2m}\lambda^2 - \mu - \frac{T}{2\pi}\int_{-\infty}^{\infty} K(\lambda - k)\{\ln(\exp[-\epsilon(k)/T] + 1)\}\,\mathrm{d}k, \tag{11}$$

Here, the pseudoenergy is given by $\epsilon(\lambda) = T\ln(\rho_{\mathrm{h}}(\lambda)/\rho(\lambda))$, which represents the single-particle excitation energy calculated from the Fermi level $\epsilon(\lambda_{\mathrm{F}}) = 0$, where $\lambda_{\mathrm{F}}$ denotes the quasi-Fermi momentum. In this case, the pressure $P$ is expressed in terms of the pseudoenergy as follows:

$$P = \frac{T}{2\pi}\int_{-\infty}^{\infty} \mathrm{d}\lambda\,\ln[1 + \exp(-\epsilon(\lambda)/T)]. \tag{12}$$

In the numerical solution of equilibrium physical quantities, given the temperature, chemical potential, one-dimensional scattering length, and one-dimensional effective range, the pseudoenergy at equilibrium is first obtained by numerically iterating Eq. (11). This result is then substituted into the following equation to calculate the quasiparticle occupation number:

$$n(\lambda) = \frac{\rho(\lambda)}{\rho(\lambda) + \rho_{\mathrm{h}}(\lambda)} = \frac{1}{1 + \exp[\epsilon(\lambda)/T]}. \tag{13}$$

Furthermore, the quasi-momentum distribution function $\rho(\lambda)$ is derived from Eq. (6). Finally, various physical quantities, such as particle number density, energy density, and entropy, are calculated.

## 2.2 Generalized hydrodynamics

GHD describes the non-equilibrium dynamic behavior of integrable systems. This theory treats the system as a collection of fluid elements in local quasi-equilibrium states[23]. Each fluid element possesses infinitely many conserved quantities. Consequently, the time evolution of quasi-particle occupation numbers satisfies the GHD equation:

$$\partial_t n(\lambda) + v^{\mathrm{eff}}\partial_x n(\lambda) + ma^{\mathrm{eff}}\partial_\lambda n(\lambda) = 0, \tag{14}$$

Here, $v^{\text{eff}}(\lambda) = (E')^{\text{dr}}(\lambda)/(p')^{\text{dr}}(\lambda)$ represents the effective velocity of quasiparticles, while $a^{\text{eff}} = -\partial_x V(x)/m$ denotes their effective acceleration (where $V(x)$ is the external potential). In the expression for effective velocity, $E(\lambda) = \hbar^2\lambda^2/(2m)$ is the bare single-particle energy, and $p(\lambda) = \hbar\lambda$ is the bare single-particle momentum. The prime symbol ′ indicates the derivative with respect to $\lambda$, while $(E')^{\text{dr}}(\lambda)$ and $(p')^{\text{dr}}(\lambda)$ are the dressed forms of the energy and momentum derivatives, respectively. For the one-dimensional p-wave Fermi gas model, the dressing operation "dr" arising from interparticle interactions is defined as

$$h_i^{\text{dr}}(\lambda) = h(\lambda) + \int_{-\infty}^{\infty} \frac{\mathrm{d}k}{2\pi} K(\lambda - k) n(k) h_i^{\text{dr}}(k), \tag{15}$$

Here, $h_i(\lambda)$ denotes the single-particle eigenvalues, specifically $h_0(\lambda) = 1, h_1(\lambda) = p, h_2(\lambda) = E$, which correspond to particle number, momentum, and energy, respectively. Furthermore, the quasimomentum distribution functions $\rho(\lambda)$ and $n(\lambda)$ are related through the dressed derivative of momentum. The specific expression is $2\pi\rho(\lambda) = n(\lambda)(p')^{\text{dr}}(\lambda)$. Thus, Eq. (6) can also be written as

$$\rho(\lambda) = \frac{n(\lambda)}{2\pi} \left[ 1 + \int_{-\infty}^{\infty} K(\lambda - k) \rho(k) \, \mathrm{d}k \right]. \tag{16}$$

## 3 Transport properties

In condensed matter physics, the transport properties of materials are typically characterized by electrical conductivity. According to linear response theory, the real part of the electrical conductivity can be decomposed into two components[44,45], namely

$$\text{Re}\sigma_{ab}(\omega) = 2\pi D_{ab}\delta(\omega) + \sigma_{ab}^{\text{reg}}(\omega), \tag{17}$$

Here, $\sigma_{ab}$ denotes the electrical conductivity, which quantifies the linear response of the current associated with operator $b$ when the system is subjected to an external field perturbation coupled to operator $a$. The first term in Eq. (17) represents dissipationless ballistic transport at zero frequency, where $D_{ab}$ is referred to as the DW, a fundamental transport coefficient in condensed matter physics[46]. The second term, $\sigma_{ab}^{\text{reg}}(\omega)$, corresponds to dissipative processes and represents the regular frequency-dependent component. In integrable systems, the DW can be expressed as a symmetric matrix, namely

$$\mathbf{D} = \begin{pmatrix} D_{nn} & D_{n\tilde{e}} \\ D_{\tilde{e}n} & D_{\tilde{e}\tilde{e}} \end{pmatrix}, \tag{18}$$

Here, $D_{nn}$ denotes the particle–particle DW, describing the response of particle current to the chemical potential gradient; $D_{n\tilde{e}} = D_{\tilde{e}n}$ represents the particle–energy DW, describing the response of energy current to the chemical potential gradient and that of particle flux to the temperature gradient, respectively; and $D_{\tilde{e}\tilde{e}}$ is the energy–energy DW, describing the response of energy flux to the temperature gradient.

Typically, the DW can be expressed via the Kubo formula[29] as the temporal and spatial integral of the current–current correlation function, namely

$$\begin{aligned} D_{ab} &= \lim_{t\to\infty} \frac{1}{t} \int_0^t \mathrm{d}t' \int_{-\infty}^{\infty} \mathrm{d}x \, \langle \widehat{J}_a(x,t') \widehat{J}_b(0,0) \rangle^{\mathrm{c}} \\ &= \lim_{t\to\infty} \int_{-\infty}^{\infty} \mathrm{d}x \, \langle \widehat{J}_a(x,t) \widehat{J}_b(0,0) \rangle^{\mathrm{c}}, \end{aligned} \tag{19}$$

Here, $\langle \cdot \rangle$ denotes the statistical average in thermal equilibrium, and $\widehat{J}(x,t)$ is the current operator. The superscript c indicates the connected correlation function, defined as $\langle \widehat{A}\widehat{B} \rangle^{\mathrm{c}} = \langle \widehat{A}\widehat{B} \rangle - \langle \widehat{A} \rangle \langle \widehat{B} \rangle$. Within the GHD framework for integrable systems, DW describes the transport behavior arising from quasiparticle motion in thermal equilibrium. This behavior can be expressed as an integral over quasimomentum space[47,48]

$$D_{ij} = \frac{1}{T} \int_{-\infty}^{\infty} \mathrm{d}\lambda \, \rho(\lambda) [v^{\mathrm{eff}}(\lambda)]^2 (1 - n(\lambda)) h_i^{\mathrm{dr}}(\lambda) h_j^{\mathrm{dr}}(\lambda), \tag{20}$$

Here, $i, j \in \{n, e, \tilde{e}\}$ correspond to $h^{\mathrm{dr}} = \{1^{\mathrm{dr}}, E^{\mathrm{dr}}, (E - \mu)^{\mathrm{dr}}\}$, respectively. This study focuses on $D_{nn}$, $D_{ne}$, $D_{n\tilde{e}}$, $D_{\tilde{e}e}$, and $D_{\tilde{e}\tilde{e}}$. We specifically examine the components $D_{nn}$, $D_{ne}$, and $D_{n\tilde{e}}$. Our analysis reveals that these components can be concisely expressed using macroscopic thermodynamic quantities. Appendix A provides the detailed derivation as follows

$$D_{nn} = \frac{\eta}{m}, \quad D_{ne} = \frac{e + P}{m}, \quad D_{n\tilde{e}} = \frac{TS}{mL}. \tag{21}$$

The universal relationship between transport coefficients and thermodynamic quantities, as given by Eq. (21), holds for all integrable systems satisfying Galilean invariance, regardless of the specific scattering channels. Compared to lattice models, integrable models in continuous space satisfy Galilean invariance due to their continuous spatial translational symmetry and momentum conservation. Furthermore, this relationship has been independently verified in one-dimensional interacting Bose gases, as detailed in Ref. [28]. Therefore, the aforementioned identity is independent of particle statistics (Fermi or Bose). From a physical perspective, this implies that the dynamic behavior of the system collapses into thermodynamic behavior. Specifically, the transport coefficient $D_{nn} = \eta/m$ remains unaffected by interactions, while $D_{n\tilde{e}} = TS/(mL)$ assumes a purely convective form, representing a dissipationless transport mechanism.

Comparing these results with classical ideal fluid mechanics, the mass current density in the latter is given by $j_m = \rho_m v$, which is determined by the mass density $\rho_m = m\eta$ and the fluid velocity $v$. The corresponding particle current density is $j_n = j_m/m = \eta v$. The transport coefficient $D_{nn} = \eta/m$, which describes the response of particle current to the chemical potential gradient, corresponds to the particle current density coefficient in classical theory. On the other hand, in classical ideal fluid mechanics, the energy current density is $j_e = \rho_m v(v^2/2 + h)$, where $h = (e + P)/\rho_m$ denotes the enthalpy per unit mass. Near equilibrium, the bulk velocity $v$ of the system approaches zero, rendering the macroscopic kinetic energy term $v^2/2$ negligible. In this regime, the energy current simplifies to $j_e \approx (e + P)v$. The transport coefficient $D_{ne} = (e + P)/m$, which describes the response of energy current to the chemical potential gradient, is consistent in form with the classical expression for energy current. These correspondences profoundly reveal the intrinsic consistency with the dissipationless convective mechanism in classical ideal fluid mechanics.

### 3.1 Ideal Fermi gas at low temperatures

For a one-dimensional ideal Fermi gas, interactions are neglected. For simplicity, we set $\hbar = 2m = 1$ in the following discussion. The corresponding pseudoenergy is $\epsilon(\lambda) = \lambda^2 - \mu$, the effective velocity is the single-particle velocity $v = 2\lambda$, and the quasi-momentum distribution is $\rho(\lambda) = n(\lambda)/(2\pi)$. In this case, the DW expression is

$$D_{ij} = \frac{1}{T}\int_{-\infty}^{\infty} \mathrm{d}\lambda \rho(\lambda) v^2(\lambda)(1 - n(\lambda))h_i(\lambda)h_j(\lambda). \tag{22}$$

At low temperatures, by calculating the particle number $N$ and energy $E_{\text{total}}$ of an ideal Fermi gas, the chemical potential and pressure are obtained using the Sommerfeld expansion as

$$\begin{aligned}
\mu &= E_{\mathrm{F}}\left(1 + \frac{\pi^2}{12}\frac{T^2}{E_{\mathrm{F}}^2} + \frac{\pi^4}{36}\frac{T^4}{E_{\mathrm{F}}^4}\right), \\
P &= \frac{2}{3}\eta E_{\mathrm{F}}\left(1 + \frac{\pi^2}{4}\frac{T^2}{E_{\mathrm{F}}^2} + \frac{\pi^4}{20}\frac{T^4}{E_{\mathrm{F}}^4}\right),
\end{aligned} \tag{23}$$

Here, $E_{\mathrm{F}} = T_{\mathrm{F}} = \pi^2\eta^2$ represent the Fermi energy and temperature, respectively. Using $S = (E_{\text{total}} - \mu N + PL)/T$, we derive the expression for entropy as

$$S = \frac{1}{T} N E_{\mathrm{F}}\left(\frac{\pi^2}{6}\frac{T^2}{E_{\mathrm{F}}^2} + \frac{\pi^4}{45}\frac{T^4}{E_{\mathrm{F}}^4}\right). \tag{24}$$

Similarly, we derive the DW for a one-dimensional ideal Fermi gas, namely

$$D_{nn} = 2\eta, \tag{25}$$

$$D_{n\tilde{e}} = 2\eta E_{\mathrm{F}}\left(\frac{\pi^2 T^2}{6E_{\mathrm{F}}^2} + \frac{\pi^4 T^4}{45E_{\mathrm{F}}^4}\right), \tag{26}$$

$$D_{\tilde{e}\tilde{e}} = 2\eta E_{\mathrm{F}}^2\left(\frac{\pi^2 T^2}{3E_{\mathrm{F}}^2} - \frac{2\pi^4 T^4}{45E_{\mathrm{F}}^4}\right). \tag{27}$$

Equations (25)–(27) indicate that in a one-dimensional ideal Fermi gas, $D_{nn}$, which characterizes particle-particle coupling, remains independent of temperature. In contrast, $D_{n\tilde{e}}$ (characterizing particle-energy coupling) and $D_{\tilde{e}\tilde{e}}$ (characterizing energy-energy coupling) are dominated by thermal excitations, with their leading terms increasing as temperature rises. Comparing Eq. (24) with Eq. (26) validates the expression for $D_{n\tilde{e}}$ in Eq. (21).

### 3.2 Transport properties of weakly interacting systems at low temperatures

The integral expression for DW in Eq. (20) can be simplified via integration by parts to yield

$$D_{ij} = \frac{1}{\pi}\int_0^{\infty} \mathrm{d}\lambda\, n(\lambda)\frac{\mathrm{d}}{\mathrm{d}\lambda}[v^{\text{eff}}(\lambda)h_i^{\text{dr}}(\lambda)h_j^{\text{dr}}(\lambda)], \tag{28}$$

At low temperatures, the integral in Eq. (28) can be evaluated using the Sommerfeld expansion.

$$D_{ij} = \frac{1}{\pi}\left[G(0) + G^{(2)}(0)\frac{\pi^2}{6\beta^2} + G^{(4)}(0)\frac{7\pi^4}{360\beta^4} + \cdots\right], \tag{29}$$

where $\beta = \frac{1}{T}$ represents the inverse temperature, and $G(\epsilon) = v^{\text{eff}}(\lambda)h_i^{\text{dr}}(\lambda)h_j^{\text{dr}}(\lambda)$. All physical quantities can be treated as functions of $\epsilon$ through the dispersion relation $\epsilon = \epsilon(\lambda)$, with the corresponding derivatives defined as $G^{(i)}(\epsilon) = \frac{\partial^i}{\partial \epsilon^i}[v^{\text{eff}}(\lambda)h_i^{\text{dr}}(\lambda)h_j^{\text{dr}}(\lambda)]$.

We now consider the regime of low temperature and weak interaction, characterized by $|l_{\text{p}}| \ll 1/\eta$. In this case, the integral kernel simplifies to $K(\lambda) \approx 2|l_{\text{p}}| + 6l_{\text{p}}^2\xi_{\text{p}}\lambda^2$, and the pseudoenergy can be expressed as $\epsilon(\lambda) = C\lambda^2 - A$, with

$$C = 1 + 2l_{\text{p}}^2\xi_{\text{p}}\pi^2\eta^3 - 6l_{\text{p}}^2\xi_{\text{p}}\mu\eta,$$

$$A = \mu + 2|l_{\text{p}}|P - 6l_{\text{p}}^2\xi_{\text{p}}\eta^5\pi^4/5 + 2l_{\text{p}}^2\xi_{\text{p}}\eta^3\mu\pi^2.$$

We first calculate the pressure. By applying integration by parts to Eq. (12) and using the Sommerfeld expansion[49], we derive the low-temperature expansion of the pressure as

$$P = \frac{2}{3}\frac{1}{\sqrt{\pi^2 C}}A^{3/2}\left[1 + \frac{\pi^2}{8}\frac{T^2}{A^2} + \frac{7\pi^4}{640}\frac{T^4}{A^4} + \cdots\right]. \tag{30}$$

Next, we use the relation $\partial P/\partial \mu = \eta$ to derive the low-temperature corrections for the chemical potential and pressure as

$$\begin{aligned} \mu &= \mu_0 + \frac{T^2}{12\eta^2}\left[1 - \frac{4}{\gamma_1^2} - \frac{8\pi^2}{\gamma_1^2\gamma_2}\right], \\ P &= P_0 + \frac{T^2}{6\eta}\left(1 + \frac{2}{\gamma_1}\right), \end{aligned} \tag{31}$$

At zero temperature, the chemical potential $\mu_0$ and pressure $P_0$ are given by

$$\mu_0 = \eta^2\pi^2[1 - 16/(3\gamma_1) + 20/\gamma_1^2 - 64\pi^2/(5\gamma_1^2\gamma_2)],$$

$$P_0 = (2/3)\pi^2\eta^3[1 - 6/\gamma_1 + 24/\gamma_1^2 - 16\pi^2/(\gamma_1^2\gamma_2)].$$

The entropy can be derived from Eq. (30).

$$S = L\left(\frac{\partial P}{\partial T}\right)|_{\mu} = \frac{TL}{6\eta}\left(1 + \frac{2}{\gamma_1} + \frac{8\pi^2}{\gamma_1^2\gamma_2}\right), \tag{32}$$

Using Eq. (21), we then obtain

$$D_{n\tilde{e}} = \frac{T^2}{3\eta}\left(1 + \frac{2}{\gamma_1} + \frac{8\pi^2}{\gamma_1^2\gamma_2}\right). \tag{33}$$

The expression indicates that as $\gamma_1 \to \infty$ (i.e., $|l_{\text{p}}| \to 0$), the system approaches the non-interacting limit. In this regime, the one-dimensional p-wave Fermi gas reduces to an ideal Fermi gas, corresponding to the zeroth-order term in the expression. Under this limit, the chemical potential, pressure, entropy, and DW of the system all converge to the respective values of an ideal Fermi gas. The first-order term $1/\gamma_1$ in Eq. (33) is proportional to the scattering length $|l_{\text{p}}|$. This proportionality reflects the linear enhancement effect of weak attractive interactions on transport. Combining Eqs. (32) and (33) reveals that entropy decreases as $\gamma_1$ increases. Similarly, $D_{n\tilde{e}}$ exhibits a corresponding decreasing trend, as indicated by the asterisk-marked data points in Fig. 2(b). The second-order term $1/(\gamma_1^2\gamma_2)$ reflects the coupled contribution of the effective range and the scattering length. This term further enhances the ballistic transport capability of the system at the second-order perturbation level. As $\gamma_2$ increases within the second-order term, both entropy and $D_{n\tilde{e}}$ decrease. This behavior demonstrates the unique regulatory characteristics of the p-wave scattering channel on low-energy transport.

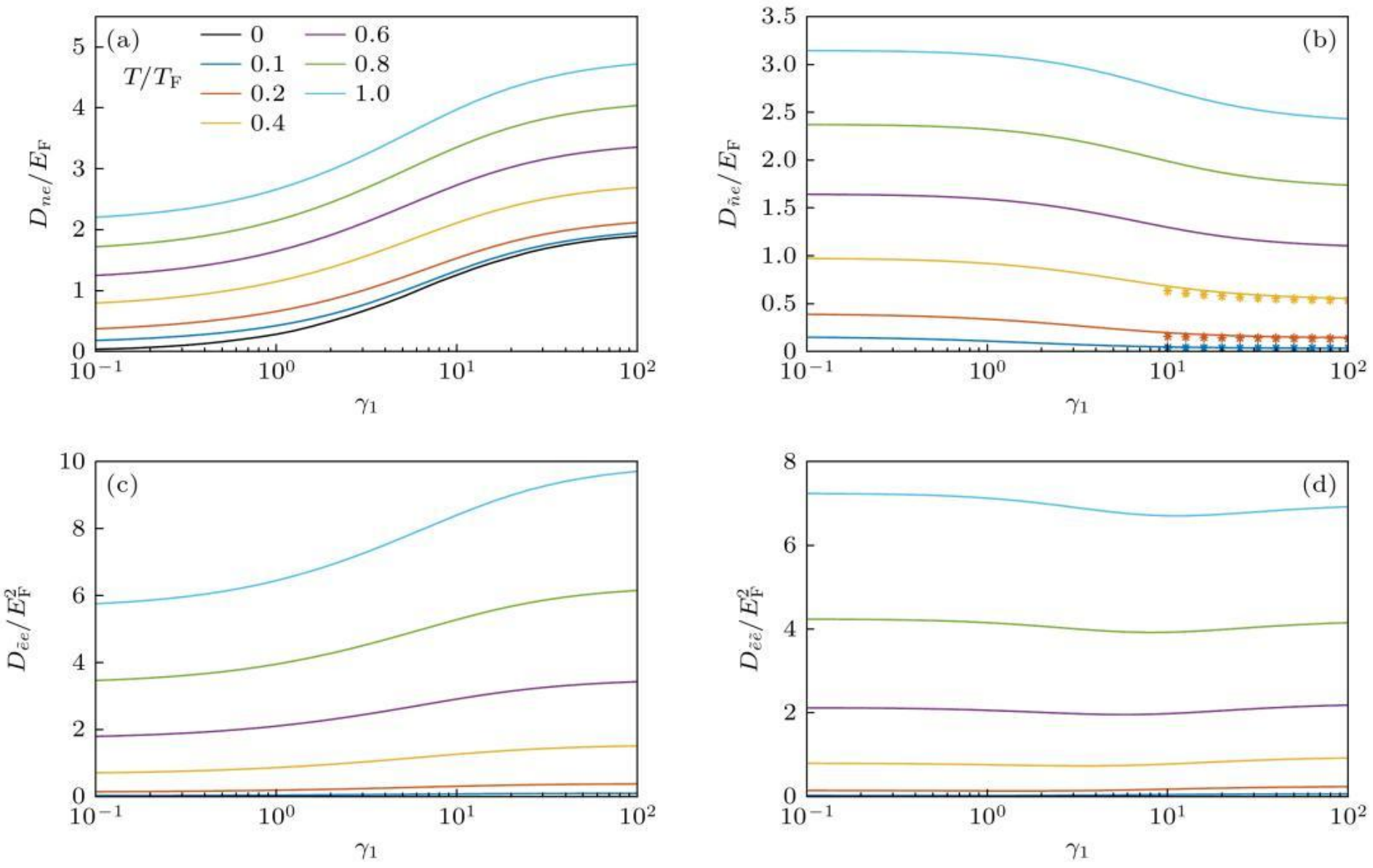

**Fig. 2.** The transport coefficients $D_{ne}$ (a), $D_{n\tilde{e}}$ (b), $D_{\tilde{e}e}$ (c), and $D_{\tilde{e}\tilde{e}}$ (d) as functions of the dimensionless interaction strength $\gamma_1$ and temperature at a fixed particle number density. The solid lines show the GHD results from Eq. (20). The asterisks in panel (b) show the low-temperature, weak-interaction result from Eq. (33). The particle number density is $\eta = 1$, the effective range is $\xi_p = 0$, and the reduced temperature takes values of $T/T_F = 0,0.1,0.2,0.4,0.6,0.8,1.0$.

## 3.3 Evolution of transport coefficients with interaction strength at finite temperature

Figure 2 illustrates the variation trends of different DW components with interparticle interaction strength and temperature at a fixed particle number density. The numerical parameters for the dimensionless interaction strength correspond to the black dashed lines in Figure 1. Overall, all DW values increase with rising temperature. Specifically, $D_{ne}$ and $D_{\tilde{e}e}$ increase continuously as $\gamma_1$ increases. These trends can be understood through the binding and dissociation of particles in the system. In the strong interaction regime (small $\gamma_1$), strong p-wave attraction causes particles to form tight condensates, resembling a non-interacting Bose gas. These condensates act as the primary charge carriers and dominate transport. As the attractive interaction weakens ($\gamma_1$ increases) and temperature rises, the condensates gradually dissociate, and the system transitions toward an ideal Fermi gas. During this process, at a fixed particle number density, the chemical potential $\mu$, energy density $e$, and pressure $P$ all increase. This enhances the energy transport capacity, leading to the increase in $D_{ne}$ and $D_{\tilde{e}e}$.

In Figure 2, $D_{n\tilde{e}}$ decreases continuously with $\gamma_1$, while $D_{\tilde{e}\tilde{e}}$ exhibits a trend of decreasing first and then increasing. The decrease in $D_{n\tilde{e}}$ shown in Figure 2(b) occurs because, as the interaction weakens ($\gamma_1$ increases), the condensates gradually dissociate. Consequently, the quasi-momentum distribution function $\rho(\lambda)$ becomes more uniform. This implies a reduction in the number of microscopic states, causing the entropy $S$ to decrease significantly as $\gamma_1$ increases, which in turn leads to a continuous decrease in $D_{n\tilde{e}}$. The non-monotonic behavior of $D_{\tilde{e}\tilde{e}}$ in Figure 2(d) reflects the transition of system transport from condensate-dominated to degenerate Fermi gas-dominated regimes. Under strong interactions, condensates dominate the initial ballistic energy transport. As the condensates disintegrate, their corresponding energy transport channels partially close, causing a decline in $D_{\tilde{e}\tilde{e}}$. Upon entering the weak interaction regime, the elevated chemical potential $\mu$ grants particles higher Fermi momentum and kinetic energy. This enables more efficient ballistic energy transport, ultimately resulting in the initial decrease followed by an increase in $D_{\tilde{e}\tilde{e}}$.

Figure 3 displays the variation trends of system transport coefficients with $\gamma_2$ at different temperatures. The numerical parameters for the dimensionless interaction strength correspond to the black solid lines in Figure 1. All DW values increase overall with rising temperature. Meanwhile, as $\gamma_2$ increases, $D_{ne}$ and $D_{\tilde{e}e}$ increase continuously, $D_{n\tilde{e}}$ decreases continuously, and $D_{\tilde{e}\tilde{e}}$ shows a trend of decreasing first and then increasing. This behavior is identical to the trends observed with $\gamma_1$. The reason is that as the dimensionless coefficients $\gamma_1$ or $\gamma_2$ decrease, the corresponding $|l_{\mathrm{p}}|$ or $\xi_{\mathrm{p}}$ increases. According to the scattering amplitude expression (1), the magnitude of the scattering amplitude rises, and the effective correlation strength of the system enhances. Simultaneously, the system energy decreases (see the black solid and dashed lines in Figure 1). Therefore, the transport coefficients exhibit the same trends with respect to changes in $\gamma_1$ or $\gamma_2$.

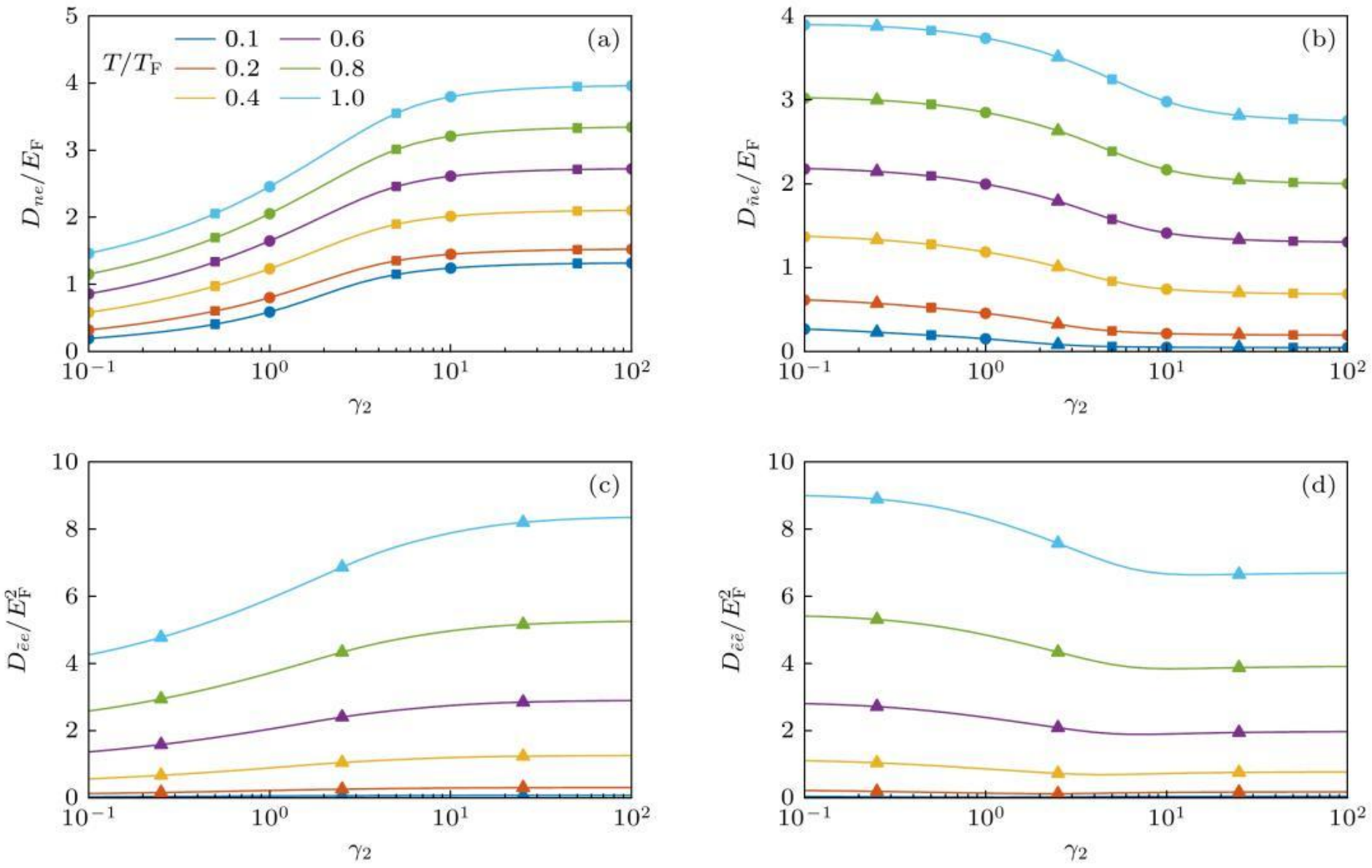

**Fig. 3.** Transport coefficients $D_{ne}$ (a), $D_{n\tilde{e}}$ (b), $D_{\tilde{e}e}$ (c), and $D_{\tilde{e}\tilde{e}}$ (d) as functions of the dimensionless interaction strength $\gamma_2$ and temperature at a fixed particle number density. Solid lines represent the results from the GHD framework using Eq. (20). The squares in panels (a) and (b) show the results under a tilted potential from Eq. (34), with a potential gradient strength $\phi = 10^{-5}$. The circles in the same panels indicate the results from a local chemical potential difference using Eq. (41), with a chemical potential difference $\delta\mu = 0.001$. The triangles in panels (b)–(d) display the results from a local temperature difference based on Eq. (42), with a temperature difference $\delta T = 0.01$. The particle number density is $\eta = 1$, the scattering length is $l_{\mathrm{p}} = -0.1$, and the reduced temperatures are $T/T_{\mathrm{F}} = 0.1,0.2,0.4,0.6,0.8,1.0$, respectively.

# 4 Asymptotic transport in non-equilibrium states

In traditional condensed matter physics, transport properties are primarily investigated based on linear response theory for equilibrium states, with the Kubo formula serving as the core tool within this theoretical framework. However, integrable systems possess infinitely many conserved quantities. Consequently, these systems cannot relax to a conventional thermal equilibrium state after being perturbed. Instead, they evolve into a steady state described by the generalized Gibbs ensemble. This ensemble is commonly used to characterize local observables of such systems under equilibrium conditions. This fundamental distinction imposes inherent limitations on traditional equilibrium-based response methods when describing non-equilibrium transport in integrable systems. To address this, researchers have gradually developed theoretical and numerical methods that directly handle non-equilibrium states. These methods investigate the real-time evolution of systems under driving forces, starting from the GHD equations or the definition of non-equilibrium steady states. This section systematically investigates the transport behavior in three typical non-equilibrium scenarios: tilted potentials, local chemical potential differences, and local temperature differences.

## 4.1 Tilted potential

A tilted potential is a linear potential realized by applying a constant external field drive. It enables the system to evolve from an initial equilibrium state to a non-equilibrium steady state within the framework of GHD. The pseudoenergy and particle occupation numbers of the initial system state can be calculated using the TBA equations (11) and (13). At time $t = 0$, a constant gradient potential $V(x) = -\phi x$ is introduced, where $\phi$ represents the gradient strength of the potential field. This corresponds to an effective acceleration of $a^{\text{eff}} = 2\phi$, after which the system evolves according to the GHD equation (14).

Under this setup, we investigate the DW of the system. The DW characterizes dissipationless current and can be defined as the asymptotic growth rate of the local current over time in response to a small and constant external field, namely

$$D_{nb} = \lim_{\phi \to 0} \lim_{t \to \infty} \frac{j_b(x,t)}{t\phi}, \tag{34}$$

Here, $b \in \{n, e, \tilde{e}\}$, and the corresponding $j_b$ denote the particle current, energy current, and effective energy current, respectively. The specific expressions are given as follows

$$j_n = \int_{-\infty}^{\infty} v^{\text{eff}}(\lambda) \rho(\lambda) \, \mathrm{d}\lambda, \tag{35}$$

$$j_e = \int_{-\infty}^{\infty} \lambda^2 v^{\text{eff}}(\lambda) \rho(\lambda) \, \mathrm{d}\lambda, \tag{36}$$

$$j_{\tilde{e}} = \int_{-\infty}^{\infty} (\lambda^2 - \mu) \, v^{\text{eff}}(\lambda) \rho(\lambda) \, \mathrm{d}\lambda = j_e - \mu j_n, \tag{37}$$

Here, the effective velocity $v^{\text{eff}}$ and the momentum distribution function $\rho(\lambda)$ both depend on the occupation number $n(\lambda)$.

Since the occupation number is uniform across all positions in coordinate space for the initial state, and the partial differential equation (14) governing the system maintains spatial translational invariance, we have $\partial n(\lambda)/\partial x = 0$. Under this condition, the partial differential equation reduces to

$$\partial_t n(\lambda) + \frac{1}{2} a^{\text{eff}} \partial_\lambda n(\lambda) = 0. \tag{38}$$

To solve for the time evolution of the occupation number, we employ the method of characteristics to solve the partial differential equation (38). We introduce a parametric curve $\lambda(t)$ that satisfies $\mathrm{d}\lambda/\mathrm{d}t = a^{\text{eff}}/2 = \phi$, yielding $\lambda(t_1) = \lambda(t_2) - (t_2 - t_1)\phi$. Along these curves, the partial differential equation reduces to the ordinary differential equation $\mathrm{d}n(t, \lambda(t))/\mathrm{d}t = 0$, which implies $n(t_1, \lambda(t_1)) = n(t_2, \lambda(t_2))$. By setting $t_1 = 0$ and $t_2 = t$, we derive the expression for the evolution of the occupation number under a tilted potential as

$$n(t, \lambda) = n(0, \lambda - t\phi). \tag{39}$$

This indicates that the occupation number at time $t$ can be obtained from the occupation number at time 0 after shifting the quasi-momentum by $-t\phi$. Subsequently, we calculate the momentum distribution function $\rho(\lambda)$ and the effective velocity $v^{\text{eff}}$ using Eq. (16). We substitute these into Eqs. (35)–(37) to compute the particle current, energy current, and effective energy current. Finally, we determine the corresponding DW using Eq. (34). As shown in Figs. 3(a) and 3(b), the DW values calculated based on the GHD theoretical formula (20) and the formula under a tilted potential (34) corroborate each other (represented by solid lines and squares, respectively). The results are consistent, verifying that both methods yield identical conclusions regarding the transport properties of the system. This further demonstrates that the transport capacity in a non-equilibrium steady state can be accurately predicted from the equilibrium thermodynamic properties of the system.

## 4.2 Local chemical potential difference

Partitioning protocols are commonly employed to study non-equilibrium transport under local chemical potential differences. This protocol considers two initially independent semi-infinite systems. The left side ($x < 0$) is in an equilibrium state with chemical potential $\mu_{\mathrm{L}} = \mu + \delta\mu/2$, while the right side ($x > 0$) is in an equilibrium state with chemical potential $\mu_{\mathrm{R}} = \mu - \delta\mu/2$. The two systems are connected at time $t = 0$ (as shown in Fig. 4). The system then evolves according to the GHD equation (14) driven by the chemical potential difference, where the effective acceleration is $a^{\mathrm{eff}} = 0$ (no external potential). Under long-time evolution, a steady state forms near the initial contact point $x = 0$, generating a light-cone region that diffuses outward from the contact point. The dynamic behavior within the light cone is characterized by a series of rays $\xi = x/t$. Along each ray, the system approaches a local quasi-steady state identified by the value of $\xi$, where $\xi$ is a dimensionless variable describing the long-time steady-state behavior. Therefore, the system dynamics can be studied by analyzing the spatiotemporal distribution of local observables as a function of $\xi$.

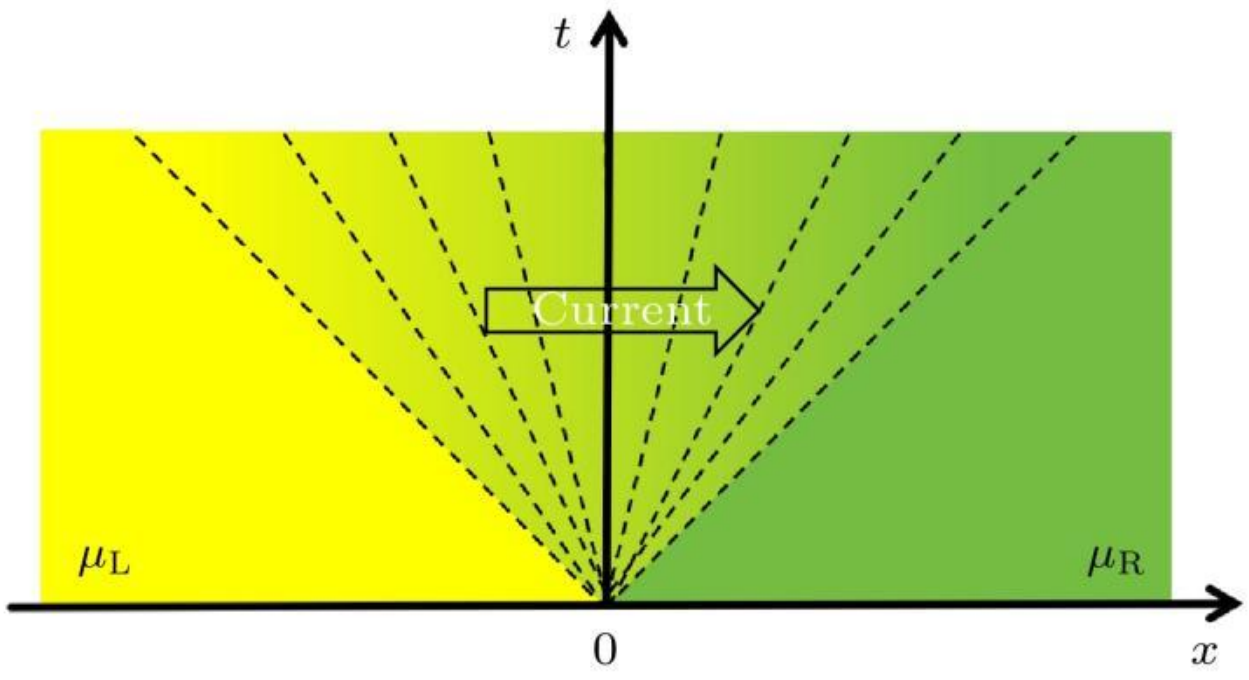

**Fig. 4.** Schematic diagram of the partitioning protocol. After connecting two subsystems with chemical potentials $\mu_{\mathrm{L}}$ and $\mu_{\mathrm{R}}$, a light-cone region emerges at the junction, where the physical quantity remains constant along each dashed line defined by $\xi = x/t$.

Within this framework, DW can be expressed as the asymptotic temporal rate of total current growth in the zero-bias limit ($\delta\mu \to 0$), namely

$$D_{nb} = \lim_{\delta\mu \to 0} \frac{\partial}{\partial \delta\mu} \lim_{t \to \infty} \frac{1}{t} \int_{-\infty}^{\infty} \mathrm{d}x \, \langle \widehat{J}_b(x,t) \rangle_{\delta\mu}. \tag{40}$$

Because the charge and current depend solely on $\xi = x/t$, Equation (40) simplifies to[44,50]

$$D_{nb} = \lim_{\delta\mu \to 0} \frac{\partial}{\partial \delta\mu} \int_{-\infty}^{\infty} \mathrm{d}\xi \, j_b(\xi)_{\delta\mu}, \tag{41}$$

Here, $j(\xi)$ denotes the expectation value of the local steady-state current density along $\xi$ from the contact point. The currents are defined in Eqs. (35)–(37). Equation (14) gives the occupation number $n(\lambda,\xi) = n_{\mathrm{L}}(\lambda)\Theta(\lambda - \lambda^*) + n_{\mathrm{R}}(\lambda)\Theta(\lambda^* - \lambda)$, where $n_{\mathrm{L}}(\lambda)$ and $n_{\mathrm{R}}(\lambda)$ represent the initial equilibrium occupation numbers on the left and right sides of the system, respectively. $\Theta$ is the step function, and $\lambda^*$ is the solution to $v^{\mathrm{eff}}(\lambda) = \xi$.

Furthermore, Figs. 3(a) and 3(b) compare the DW calculated using GHD analytical theory (solid lines) with the DW computed under a local chemical potential difference (dots). The results remain in excellent agreement, demonstrating the consistency of these two methods in investigating the transport properties of the system.

## 4.3 Local temperature difference

Similar to the case of local chemical potential difference, we consider the non-equilibrium evolution process under a local temperature difference. The left side of the system ($x < 0$) is in a thermodynamic equilibrium state at temperature $T_{\mathrm{L}} = T + \delta T/2$, while the right side ($x > 0$) is in a thermodynamic equilibrium state at temperature $T_{\mathrm{R}} = T - \delta T/2$. The two subsystems are brought into contact at $t = 0$, as illustrated in a schematic similar to Fig. 4. This method induces non-equilibrium dynamics through a temperature gradient. The DW can be expressed as the time-asymptotic rate of total current growth in the limit $\delta T \to 0$:

$$D_{\tilde{e}b} = T \lim_{\delta T \to 0} \frac{\partial}{\partial \delta T} \int_{-\infty}^{\infty} \mathrm{d}\xi\, j_b(\xi)_{\delta T}. \tag{42}$$

The definitions of the corresponding particle current and energy current are given in Eqs. (35)—(37).

Figure 5 illustrates the distribution of particle current and effective energy current as functions of $\xi/v_{\mathrm{F}}$ for different $\gamma_2$ values under identical particle number density. Both quantities exhibit symmetric distributions centered at $\xi/v_{\mathrm{F}} = 0$. In Fig. 5(a), the particle current displays a sharp peak at $\xi = 0$ for small $\gamma_2$, with rapid decay to zero on both sides. As $\gamma_2$ increases, the central region gradually becomes depressed, and a double-peak structure emerges at $\xi = \pm v_{\mathrm{s}}$ on both sides, where $v_{\mathrm{s}} = [E'(\lambda_{\mathrm{F}})]^{\mathrm{dr}}/[p'(\lambda_{\mathrm{F}})]^{\mathrm{dr}}|_{T=0}$ represents the speed of sound. Under these conditions, the overall peak magnitude decreases while the distribution width increases. In the regime of strong interactions (very small $\gamma_2$), the system is in a strongly correlated state resembling non-interacting bosons. The quasi-momentum concentrates near $\lambda = 0$, causing the particle and energy currents to be highly localized at $\xi = 0$ and forming a sharp single peak, as shown by the blue curve in Fig. 5. Conversely, when interactions are weak (large $\gamma_2$), the system approaches an ideal Fermi gas. The emergence of the double-peak structure in the particle current originates from contributions of particles near the Fermi surface. For instance, the right-side peak arises because the equilibrium occupation number within the Fermi surface at high temperature $T_{\mathrm{L}}$ is nearly unity, similar to that at low temperature $T_{\mathrm{R}}$. However, there are more high-momentum particles near the Fermi surface at high temperature than at low temperature, resulting in a net particle flow to the right. Since the effective velocity of these particles equals the speed of sound, the right-side peak also appears at the speed of sound. Similarly, the left-side peak stems from differences in occupation numbers at negative Fermi momenta.

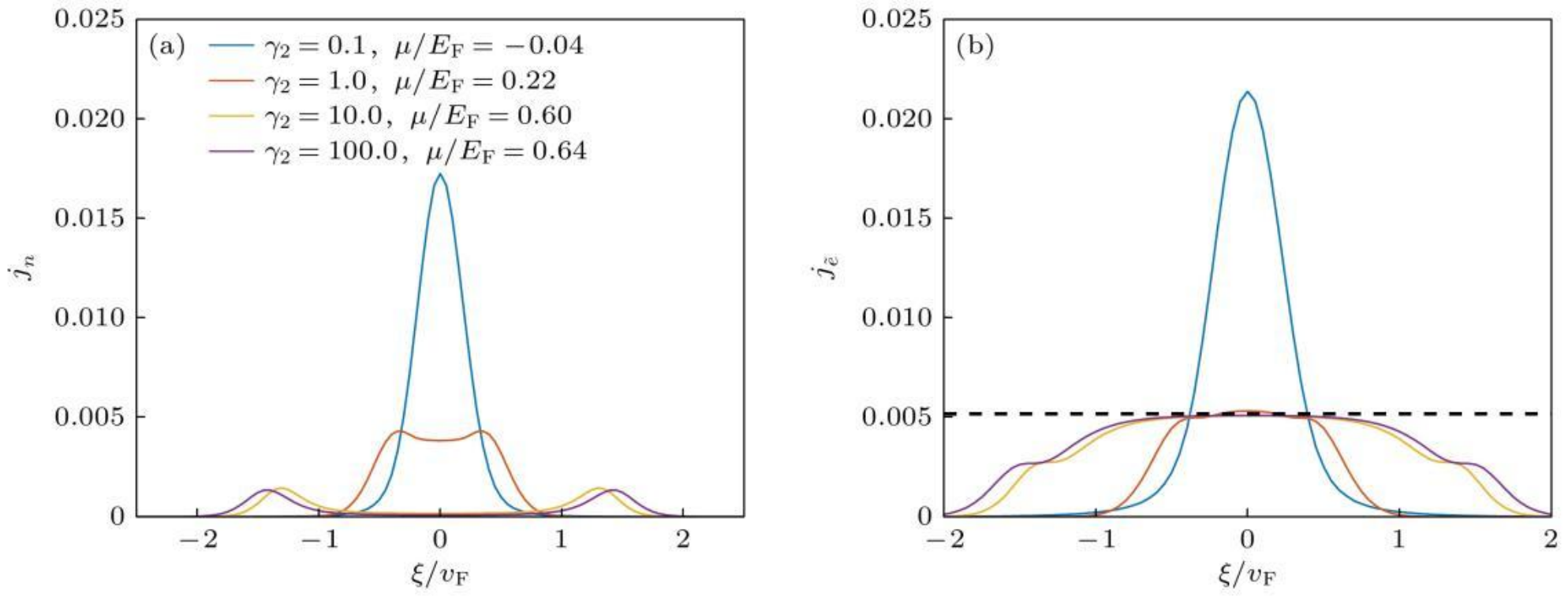

**Fig. 5.** The variation of (a) particle current and (b) effective energy current with $\xi/v_{\mathrm{F}}$ at different $\gamma_2$. The dashed lines show the predictions of conformal field theory (CFT), where $v_{\mathrm{F}} = 2\pi\eta$ is the Fermi velocity. The particle number density is $\eta = 1$, the reduced temperature is $T/T_{\mathrm{F}} = 0.1$, the temperature difference is $\delta T = 0.01$, and the dimensionless parameter $\gamma_1 = 10$, $\gamma_2$ takes values of 0.1, 1, 10, and 100, respectively.

When $\gamma_2$ is small, the energy flow curve in Fig. 5(b) exhibits a sharp single peak. However, as $\gamma_2$ increases, the central peak height decreases and forms a plateau near $\xi = 0$. Simultaneously, small plateaus emerge at $\xi = \pm v_{\mathrm{s}}$ on both sides, broadening the overall distribution range. According to CFT[21], the energy flow corresponding to an ideal Fermi gas tends toward a uniform value of $j_{\tilde{e}} = \pi(T_{\mathrm{L}}^2 - T_{\mathrm{R}}^2)/12 = (\pi/6)T\delta T$ within the steady-state light cone formed near $x = 0$. As shown in Fig. 5(b), the height of the plateau formed near $\xi = 0$ for the energy flow under weak interaction aligns with the CFT result (dashed line in the figure).

Equation (42) indicates that as $\delta T \to 0$, this integral (i.e., the area enclosed by the flow distribution curve and the horizontal axis) is approximately proportional to the corresponding transport coefficient. Based on this relationship, we can directly estimate the corresponding transport coefficient using the CFT result.

$$D_{\tilde{e}\tilde{e}} = T\frac{\partial}{\partial \delta T}(2j_{\tilde{e}}v_{\mathrm{F}}) = 2\eta\frac{\pi^2 T^2}{3}. \tag{43}$$

This result aligns with the low-temperature expansion of the one-dimensional ideal Fermi gas (27), confirming the validity of the DW. Figure 5 clearly shows that as $\gamma_2$ increases, the area enclosed by the particle current decreases, corresponding to a reduction in $D_{n\tilde{e}}$. At the same temperature, when $\gamma_2$ is small, quasiparticles concentrate near $\lambda = 0$, allowing many particles to participate in transport. Conversely, when $\gamma_2$ is large, only a few particles near the Fermi surface are excited. This reduces the transport capacity of the particle current, leading to a decrease in $D_{n\tilde{e}}$. The area enclosed by the energy current first decreases and then increases, corresponding to a non-monotonic behavior in $D_{\tilde{e}\tilde{e}}$. The initial decrease stems from the same mechanism as the particle current: reduced transport due to fewer excited particles. The subsequent increase arises from the increase in particle momentum. Specifically, the expression for energy current includes a squared momentum term, making it more sensitive to high-energy quasiparticles. As $\gamma_2$ increases, the Fermi momentum rises, enhancing the weight of high-energy particles. This restores the transport capacity of the energy current, resulting in the observed trend for $D_{\tilde{e}\tilde{e}}$. This behavior is fully consistent with the numerical results (triangles) under local temperature differences shown in Figures 3(b) and 3(d). It also agrees well with the theoretical results (solid lines) within the GHD framework.

## 5 Transport properties in the quantum critical region

Beyond transport behaviors regulated by interaction strength, the quantum critical region[18] is central to understanding quantum many-body systems. From a microscopic perspective, the quantum critical state describes a unique condition where thermal and quantum fluctuations are strongly coupled during a quantum phase transition[51] at absolute zero. In one-dimensional Fermi gases, the fundamental quantum phase transition is driven by chemical potential. The system transitions from a vacuum state ($\mu < 0$, no particles) to a finite-density Fermi state ($\mu > 0$), with the critical point at $\mu_{\mathrm{c}} = 0$. Its most notable feature is the universal scaling behavior of thermodynamic properties near the critical point.

Consider the transport characteristics under the weak interaction approximation $|l_{\mathrm{p}}| \ll 1/\eta$ at finite temperatures. Based on the GHD framework, we use Equation (28) to calculate the transport coefficients. Retaining terms up to the second order in $l_{\mathrm{p}}$, we derive the following expression for the DW:

$$D_{nn} = \frac{1}{\pi}G_0\left(1 + \frac{1}{\pi}|l_{\mathrm{p}}|G_0 + \frac{1}{\pi^2}l_{\mathrm{p}}^2G_0^2 + \frac{6}{\pi}l_{\mathrm{p}}^2\xi_{\mathrm{p}}G_2\right), \tag{44}$$

$$\begin{aligned} D_{n\tilde{e}} &= \frac{1}{\pi}(3G_2 - G_0\mu) + \frac{1}{\pi^2}|l_{\mathrm{p}}|(G_0G_2 - \mu G_0^2) \\ &\quad + \frac{1}{\pi^3}l_{\mathrm{p}}^2G_0(G_2G_0 - \mu G_0^2) \\ &\quad - \frac{6}{\pi^2}l_{\mathrm{p}}^2\xi_{\mathrm{p}}\left(\frac{3}{2}G_2^2 + \mu G_0G_2 - \frac{1}{2}G_0G_4\right), \end{aligned} \tag{45}$$

$$\begin{aligned} D_{\tilde{e}\tilde{e}} &= \frac{1}{\pi}(5G_4 + G_0\mu^2 - 6\mu G_2) \\ &\quad + \frac{1}{\pi^2}|l_{\mathrm{p}}|(-5G_0G_4 + 6G_2^2 - 2G_0\mu G_2 + G_0^2\mu^2) \\ &\quad + \frac{1}{\pi^3}l_{\mathrm{p}}^2(G_0G_2^2 - 2\mu G_2G_0^2 + \mu^2G_0^3) \\ &\quad + \frac{3}{\pi^2}l_{\mathrm{p}}^2\xi_{\mathrm{p}}(G_4G_2 - 7G_0G_6 + 6G_2^2\mu + 2\mu^2G_0G_2 - 2G_0\mu G_4). \end{aligned} \tag{46}$$

The moments appearing in Eqs. (44)–(46) are defined by

$$G_{2i} = \int_{-\infty}^{\infty} \mathrm{d}\lambda\, n(\lambda)\lambda^{2i} = -C^{-s}T^s\mathrm{Li}_s[-\exp(A/T)]\Gamma(s), \tag{47}$$

In Eq. (47), $i = 0,1,2,3,\cdots$, $s = i + 1/2$, $C = 1 - 6l_{\mathrm{p}}^2\xi_{\mathrm{p}}P$, and

$$A = \mu + 2|l_{\mathrm{p}}|P - 3/(2\sqrt{\pi})l_{\mathrm{p}}^2\xi_{\mathrm{p}}T^{5/2}\mathrm{Li}_{5/2}(-\exp(A/T)).$$

The term $\mathrm{Li}_s(z)$ denotes the polylogarithm function[32], and $\Gamma(x)$ represents the gamma function. Near the critical region, we expand the polylogarithm functions in Eqs. (44)—(46) to the leading order. We neglect higher-order contributions from the effective range, retaining only terms up to the first order in $|l_{\mathrm{p}}|$. This yields the scaling equation satisfied by the DW in the quantum critical region:

$$D_{nn} = -\frac{1}{\sqrt{\pi}}T^{1/2}\mathrm{Li}_{1/2}(-\mathrm{e}^{\Delta\mu/T}) + \frac{1}{\pi}|l_{\mathrm{p}}|T[\mathrm{Li}_{1/2}(-\mathrm{e}^{\Delta\mu/T})]^2, \tag{48}$$

$$\begin{aligned} D_{n\tilde{e}} &= -\frac{3}{2\sqrt{\pi}}T^{3/2}\mathrm{Li}_{3/2}(-\mathrm{e}^{\Delta\mu/T}) + \frac{1}{\sqrt{\pi}}T^{1/2}\mathrm{Li}_{1/2}(-\mathrm{e}^{\Delta\mu/T})\mu \\ &\quad - \frac{1}{\pi}|l_{\mathrm{p}}|\mu T[\mathrm{Li}_{1/2}(-\mathrm{e}^{\Delta\mu/T})]^2, \end{aligned} \tag{49}$$

$$\begin{aligned} D_{\tilde{e}\tilde{e}} &= -\frac{15}{4\sqrt{\pi}}T^{5/2}\mathrm{Li}_{5/2}(-\mathrm{e}^{\Delta\mu/T}) - \frac{1}{\sqrt{\pi}}T^{1/2}\mathrm{Li}_{1/2}(-\mathrm{e}^{\Delta\mu/T})\mu^2 \\ &\quad + \frac{1}{\sqrt{\pi}}3\mu T^{3/2}\mathrm{Li}_{3/2}(-\mathrm{e}^{\Delta\mu/T}) + \frac{1}{\pi^2}|l_{\mathrm{p}}|T[\mathrm{Li}_{1/2}(-\mathrm{e}^{\Delta\mu/T})]^2\pi\mu^2. \end{aligned} \tag{50}$$

Here, $\Delta\mu = \mu - \mu_{\mathrm{c}}$ denotes the deviation of the chemical potential from the critical point. We observe correction terms involving $|l_{\mathrm{p}}|T$ in the scaling equations (48)—(50). These terms reflect perturbative corrections to critical transport arising from weak attractive scattering lengths. This implies that the validity of the perturbative expansion requires a small parameter condition. Specifically, when the scattering length $|l_{\mathrm{p}}|$ is large, the temperature $T$ must be sufficiently low. Thus, although p-wave interactions do not alter the universal critical exponents, they affect the temperature range over which the scaling behavior of transport coefficients applies.

Generally, the particle number density near the critical point $\mu \approx \mu_{\mathrm{c}}$ can be expressed as[52]

$$\eta(\mu, T) - \eta_{\mathrm{r}}(T, \mu) = T^{\frac{d}{z}+1-\frac{1}{\nu z}}\varphi\left(\frac{\mu - \mu_{\mathrm{c}}}{T^{1/\nu z}}\right), \tag{51}$$

Here, $\eta_{\mathrm{r}}$ represents the regular part of the particle number density, $d$ denotes the system dimension, $z$ is the dynamic exponent, and $\nu$ is the correlation length exponent. The function $\varphi(x)$ is a universal function describing the particle number density near the critical point. Since $D_{nn}$ is proportional to the particle number density, combining its scaling equation with the aforementioned scaling form yields $d/z + 1 - 1/(\nu z) = 1/2$ and $1/(\nu z) = 1$. Consequently, the dynamic exponent is $z = 2$ and the correlation length exponent is $\nu = 1/2$. Therefore, the scaling behavior of DW is fully consistent with the critical exponents of a non-interacting Fermi gas[51], and its dominant region is also defined by $T > |\mu - \mu_{\mathrm{c}}|$. On this basis, the leading terms of $D_{n\tilde{e}}$ and $D_{\tilde{e}\tilde{e}}$ incorporate the energy scaling dimension of $1$ in addition to the particle number scaling exponent of $1/2$. This results in temperature dependencies of $T^{3/2}$ and $T^{5/2}$, respectively, further confirming the self-consistency of the scaling theory near this quantum critical point.

As shown in Figure 6, the numerical calculations based on Equation (28) under GHD agree well with the scaling equations (48)–(50) derived from Polylog theory. Together, they demonstrate the regulation of transport coefficients by the chemical potential at different temperatures. Figures 6(a)–(c) show that the rescaled DW curves intersect at the phase transition point $\mu_{\mathrm{c}} = 0$, directly reflecting the existence of the quantum critical point. The figures indicate that $D_{n\tilde{e}}$ (Figure 6(b)) first increases and then decreases with $\mu$, with the peak appearing near $\mu = 0$. The fundamental reason for this phenomenon is that at low temperatures, the system approaches a vacuum state with particle occupation number $n \to 0$ as $\mu \to -\infty$. Conversely, as $\mu \to +\infty$, the occupation number approaches $n \to 1$, meaning all single-particle states are fully occupied and the entropy approaches zero. Near $\mu = 0$, the system lies between these two limits. Here, particle-hole excitations are most significant, and the microscopic disorder (entropy) reaches its maximum, leading to the peak in $D_{n\tilde{e}}$. Furthermore, as the temperature decreases, the peak position moves closer to $\mu = 0$.

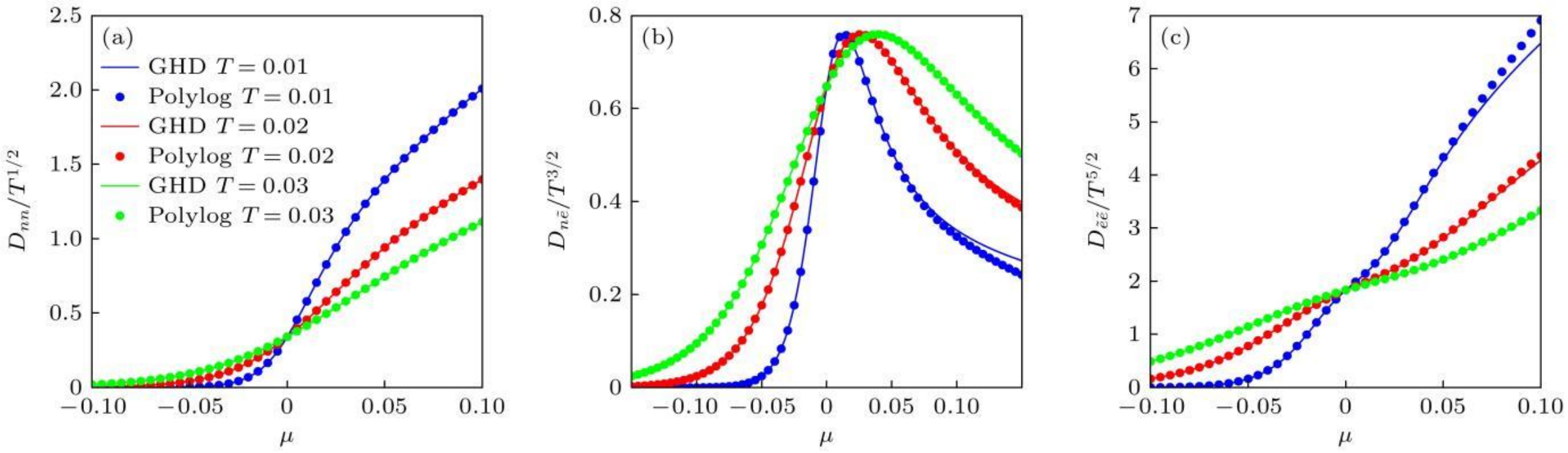

**Fig. 6.** Transport coefficients $D_{nn}$ (a), $D_{n\tilde{e}}$ (b), and $D_{\tilde{e}\tilde{e}}$ (c) in the quantum critical region as functions of chemical potential $\mu$ and temperature. The solid lines represent the numerical results from the GHD framework using Eq. (28), and the dots indicate the results calculated from the scaling equations (48)–(50) satisfied in the quantum critical region. The scattering length is $l_{\mathrm{p}} = -0.01$, the effective range is $\xi_{\mathrm{p}} = 0$, and the temperatures are taken as $T = 0.01,0.02,0.03$, respectively.

# 6 Conclusion

This study systematically investigates the transport properties of one-dimensional p-wave Fermi gases. Using BA and GHD, we analyze the DW of this model in both equilibrium and non-equilibrium states. The research reveals that the transport behavior of the system is fundamentally described by its equilibrium thermodynamic quantities, such as particle number density, energy density, and entropy. Regarding the equilibrium state, we first analyze the weak interaction limit at low temperatures. We analytically obtain the low-temperature expansions of thermodynamic quantities and the DW using the Sommerfeld expansion. Simultaneously, we explore the variation of the DW with interaction strength and temperature. Subsequently, we analyze the evolution of three protocols in the non-equilibrium state: tilted potential, local chemical potential difference, and local temperature difference. These processes are all described by the GHD equations. The transport coefficients obtained from numerical calculations in the steady state are fully consistent with the results from integral expressions. This consistency further supports the reliability of the theoretical framework. Furthermore, we derive universal scaling equations for the transport coefficients using Polylogarithm functions. We observe clear scaling behavior near the quantum phase transition point. The corresponding temperature dependence aligns with the universality class characterized by the dynamic exponent $z = 2$ and the correlation length exponent $\nu = 1/2$, thereby verifying the self-consistency of the theory. This work comprehensively demonstrates the thermodynamic nature of ballistic transport in one-dimensional p-wave Fermi gases, the characteristics of non-equilibrium steady states, and the scaling laws in the quantum critical region. It not only deepens the understanding of transport behavior in one-dimensional integrable systems but also provides an important reference for understanding non-equilibrium transport in other one-dimensional integrable quantum many-body systems through the established theoretical framework and computational results.

We thank Professor Xi-Wen Guan of the Innovation Academy for Precision Measurement Science and Technology, Chinese Academy of Sciences, for helpful discussions.

## Appendix A

This appendix details the derivation of the concise expressions for the transport coefficients $D_{nn}$, $D_{ne}$, and $D_{n\tilde{e}}$ (i.e., Eq. (21)). These transport coefficients are initially defined by Eq. (20). The core of the derivation utilizes expressions for certain thermodynamic quantities and the properties of dressed equation operations. This process ultimately transforms the integral expressions into well-known fundamental thermodynamic quantities.

We first calculate $D_{nn}$, which is defined as

$$D_{nn} = \frac{1}{T} \int_{-\infty}^{\infty} \mathrm{d}\lambda \rho(\lambda) [v^{\mathrm{eff}}(\lambda)]^2 (1 - n(\lambda)) 1^{\mathrm{dr}}(\lambda) 1^{\mathrm{dr}}(\lambda). \tag{A1}$$

Equation (13) yields the derivative of the occupation number $n(\lambda)$ with respect to $\lambda$.

$$\frac{\mathrm{d}n(\lambda)}{\mathrm{d}\lambda} = \frac{\mathrm{d}}{\mathrm{d}\lambda} \frac{1}{1 + \exp[\epsilon(\lambda)/T]} = -\frac{1}{T} n(\lambda)[1 - n(\lambda)] \frac{\mathrm{d}\epsilon(\lambda)}{\mathrm{d}\lambda}. \tag{A2}$$

Using the definition of effective velocity

$$v^{\mathrm{eff}}(\lambda) = \frac{(E')^{\mathrm{dr}}(\lambda)}{(p')^{\mathrm{dr}}(\lambda)} = \frac{\hbar}{m} \frac{\lambda^{\mathrm{dr}}}{1^{\mathrm{dr}}} = \frac{\mathrm{d}\epsilon(\lambda)}{\mathrm{d}\lambda} \frac{1}{2\pi\hbar\rho^{\mathrm{tot}}(\lambda)}, \tag{A3}$$

where $1^{\mathrm{dr}}(\lambda) = 2\pi\rho^{\mathrm{tot}}(\lambda) = 2\pi\rho(\lambda)/n(\lambda)$. The total density of states satisfies $\rho^{\mathrm{tot}}(\lambda) = \rho(\lambda) + \rho_{\mathrm{h}}(\lambda) = \rho(\lambda)/n(\lambda)$. The derivative $\mathrm{d}\epsilon(\lambda)/\mathrm{d}\lambda$ can be expressed in terms of $\rho(\lambda)$ and $v^{\mathrm{eff}}$. Substituting this into Eq. (A2) yields

$$\frac{\mathrm{d}n(\lambda)}{\mathrm{d}\lambda} = -\frac{2\pi\hbar}{T} [1 - n(\lambda)]\rho(\lambda)v^{\mathrm{eff}}(\lambda). \tag{A4}$$

Substituting Equations (A3) and (A4) and the expression for $1^{\mathrm{dr}}$ into Equation (A1) yields the following rewritten form of $D_{nn}$:

$$\begin{aligned} D_{nn} &= -\frac{1}{2\pi m} \int_{-\infty}^{\infty} \mathrm{d}\lambda \frac{\mathrm{d}n(\lambda)}{\mathrm{d}\lambda} \lambda^{\mathrm{dr}} 1^{\mathrm{dr}}(\lambda) \\ &= -\frac{1}{m} \int_{-\infty}^{\infty} \mathrm{d}\lambda \lambda^{\mathrm{dr}} \frac{\mathrm{d}n(\lambda)}{\mathrm{d}\lambda} \frac{\rho(\lambda)}{n(\lambda)}. \end{aligned} \tag{A5}$$

Based on the BA integral equation (16), the derivative of the momentum distribution function $\rho(\lambda)$ with respect to $\lambda$ can be calculated.

$$
\begin{aligned}
\frac{\mathrm{d}\rho(\lambda)}{\mathrm{d}\lambda} &= \frac{\mathrm{d}}{\mathrm{d}\lambda}\left\{\frac{n(\lambda)}{2\pi}\left[1+\int_{-\infty}^{\infty} K(\lambda-k)\rho(k)\,\mathrm{d}k\right]\right\} \\
&= \frac{\mathrm{d}n(\lambda)}{\mathrm{d}\lambda}\frac{\rho(\lambda)}{n(\lambda)}+\frac{n(\lambda)}{2\pi}\int_{-\infty}^{\infty}\frac{\mathrm{d}}{\mathrm{d}\lambda}K(\lambda-k)\rho(k)\,\mathrm{d}k,
\end{aligned}
\tag{A6}
$$

The integral term can be simplified using integration by parts. Substituting the simplified result into Equation (A6) yields

$$
\frac{\mathrm{d}n(\lambda)}{\mathrm{d}\lambda}\frac{\rho(\lambda)}{n(\lambda)} = \frac{\mathrm{d}\rho(\lambda)}{\mathrm{d}\lambda}-\frac{n(\lambda)}{2\pi}\int_{-\infty}^{\infty}\mathrm{d}k K(\lambda-k)\frac{\mathrm{d}}{\mathrm{d}k}\rho(k). \tag{A7}
$$

Finally, substituting Equation (A7) into Equation (A5) and performing a variable substitution yields

$$
D_{nn} = -\frac{1}{m}\int_{-\infty}^{\infty}\mathrm{d}\lambda\frac{\mathrm{d}\rho(\lambda)}{\mathrm{d}\lambda}[\lambda^{\mathrm{dr}}-\frac{1}{2\pi}\int_{-\infty}^{\infty}\mathrm{d}k n(k)k^{\mathrm{dr}}K(\lambda-k)], \tag{A8}
$$

At this point, the integral equation satisfied by the dressed momentum $\lambda^{\mathrm{dr}}$ emerges.

$$
\lambda^{\mathrm{dr}} = \lambda+\frac{1}{2\pi}\int_{-\infty}^{\infty}\mathrm{d}k K(\lambda-k)n(k)k^{\mathrm{dr}}. \tag{A9}
$$

By applying this equation and the method of integration by parts, Equation (A8) becomes

$$
D_{nn} = \frac{1}{m}\int_{-\infty}^{\infty}\mathrm{d}\lambda\rho(\lambda) = \frac{\eta}{m}, \tag{A10}
$$

Here, $\eta = N/L$ denotes the particle number density.

We now calculate $D_{ne}$, which is defined as

$$
D_{ne} = \frac{1}{T}\int_{-\infty}^{\infty}\mathrm{d}\lambda\rho(\lambda)[v^{\mathrm{eff}}(\lambda)]^2(1-n(\lambda))1^{\mathrm{dr}}(\lambda)E^{\mathrm{dr}}(\lambda), \tag{A11}
$$

Here, $E = (\hbar\lambda)^2/(2m)$. Following steps similar to those used to derive $D_{nn}$ and employing relation (A4), we can rewrite the definition as

$$
D_{ne} = -\frac{1}{2\pi m}\int_{-\infty}^{\infty}\mathrm{d}\lambda\frac{\mathrm{d}n(\lambda)}{\mathrm{d}\lambda}\lambda^{\mathrm{dr}}E^{\mathrm{dr}}(\lambda). \tag{A12}
$$

After introducing an auxiliary function $F(\lambda) = n(\lambda)E^{\mathrm{dr}}(\lambda)$ and differentiating $F(\lambda)$, we obtain

$$
\frac{\mathrm{d}F(\lambda)}{\mathrm{d}\lambda} = \frac{\mathrm{d}n(\lambda)}{\mathrm{d}\lambda}E^{\mathrm{dr}}(\lambda)+\frac{\hbar^2\lambda}{m}n(\lambda)+\frac{n(\lambda)}{2\pi}\int_{-\infty}^{\infty}K(\lambda-k)\frac{\mathrm{d}}{\mathrm{d}k}F(k)\,\mathrm{d}k. \tag{A13}
$$

Substituting Eq. (A13) into Eq. (A12) and performing a variable substitution, we again utilize the integral equation for the dressed momentum (A9) to eliminate the terms containing the integral kernel. After integration by parts, we obtain

$$
D_{ne} = \frac{1}{2\pi m}\int_{-\infty}^{\infty}\mathrm{d}\lambda n(\lambda)E^{\mathrm{dr}}(\lambda)+\frac{1}{2\pi m}\frac{\hbar^2}{m}\int_{-\infty}^{\infty}\mathrm{d}\lambda\lambda^{\mathrm{dr}}\lambda n(\lambda). \tag{A14}
$$

Leveraging the duality property of the dressing operation, namely

$$\int_{-\infty}^{\infty} \mathrm{d}\lambda g^{\mathrm{dr}}(\lambda)n(\lambda)G(\lambda) = \int_{-\infty}^{\infty} \mathrm{d}\lambda g(\lambda)n(\lambda)G^{\mathrm{dr}}(\lambda), \tag{A15}$$

the first integral term in Equation (A14) can be simplified to

$$\begin{aligned} \frac{1}{2\pi m}\int_{-\infty}^{\infty} \mathrm{d}\lambda\, n(\lambda)E^{\mathrm{dr}}(\lambda) &= \frac{1}{2\pi m}\int_{-\infty}^{\infty} \mathrm{d}\lambda\, n(\lambda)E(\lambda)I^{\mathrm{dr}}(\lambda) \\ &= \frac{1}{2\pi m}\frac{\hbar^2}{2m}\int_{-\infty}^{\infty} \mathrm{d}\lambda\, \lambda^2 \cdot 2\pi\rho(\lambda) = \frac{e}{m}, \end{aligned} \tag{A16}$$

where $e = \hbar^2/(2m)\int_{-\infty}^{\infty} \mathrm{d}\lambda\lambda^2\rho(\lambda)$ represents the energy density. The pressure P is

$$P = \frac{T}{2\pi}\int_{-\infty}^{\infty} \mathrm{d}\lambda \ln[1 + \mathrm{e}^{-\epsilon(\lambda)/T}] = \frac{\hbar^2}{2\pi m}\int_{-\infty}^{\infty} \mathrm{d}\lambda\lambda n(\lambda)\lambda^{\mathrm{dr}}, \tag{A17}$$

Comparing Eq. (A17) with the second integral term in Eq. (A14), the latter equals $P/m$. Consequently, we obtain

$$D_{ne} = \frac{e + P}{m}. \tag{A18}$$

We now calculate $D_{n\tilde{e}}$, which is defined as

$$D_{n\tilde{e}} = \frac{1}{T}\int_{-\infty}^{\infty} \mathrm{d}\lambda\rho(\lambda)[v^{\mathrm{eff}}(\lambda)]^2(1 - n(\lambda))1^{\mathrm{dr}}(\lambda)[E - \mu]^{\mathrm{dr}}(\lambda). \tag{A19}$$

By applying the properties of the dressing operation, we have $[E - \mu]^{\mathrm{dr}}(\lambda) = E^{\mathrm{dr}}(\lambda) - \mu 1^{\mathrm{dr}}(\lambda)$. Substituting this into Eq. (A19) yields

$$D_{n\tilde{e}} = D_{ne} - \mu D_{nn} = \frac{e + P}{m} - \mu\frac{\eta}{m}. \tag{A20}$$

From thermodynamic relations, the Gibbs free energy $G = E - TS - \mu N = -PL$; therefore, $e + P - \mu\eta = TS/L$, and thus

$$D_{n\tilde{e}} = \frac{TS}{mL}. \tag{A21}$$

In summary, concise thermodynamic expressions for the transport coefficients were derived.

$$D_{nn} = \frac{\eta}{m}, D_{ne} = \frac{e + P}{m}, D_{n\tilde{e}} = \frac{TS}{mL}. \tag{A22}$$

These results indicate that the transport coefficients are directly related to thermodynamic quantities in equilibrium, such as particle number density, energy density, pressure, and entropy. This provides an important foundation for studying transport behavior in integrable systems.

# References

[1] Venu V, Xu P, Mamaev M, Corapi F, Bilitewski T, D’Incao J P, Fujiwara C J, Rey A M, Thywissen J H 2023 *Nature* **613** 262

[2] Guan X W, He P 2022 *Rep. Prog. Phys.* **85** 114001

[3] Yan X C, Sun D L, Wang L, Min J, Peng S G, Jiang K J 2021 *Chin. Phys. Lett.* **38** 056701

[4] Yan X C, Sun D L, Wang L, Min J, Peng S G, Jiang K J 2022 *Chin. Phys. B* **31** 016701

[5] Zhao G D, Xia J, Liu Y, Zhou Y Z, Zhou C H, Guo F, Wang W H, He D J, Feng M, Liang T, Ren J, Xu Q F, Meng J W, Gao F, Shen Y, Lu X T, Lu B Q, Wang Y B, Hu X H, Tan W, Zou H X, Chang H 2025 *Chin. Phys. Lett.* **42** 063701

[6] Chin C, Grimm R, Julienne P, Tiesinga E 2010 *Rev. Mod. Phys.* **82** 1225

[7] Diao P P, Deng S J, Li F, Wu H B 2019 *Acta Phys. Sin.* **68** 046702

[8] Newbury N R, Myatt C J, Wieman C E 1995 *Phys. Rev. A* 51 R2680(R)

[9] Lieb E H, Liniger W 1963 *Phys. Rev.* **130** 1605

[10] Yang C N 1967 *Phys. Rev. Lett.* **19** 1312

[11] Gaudin M 1967 *Phys. Lett. A* **24** 55

[12] Lieb E H, Wu F Y 1968 *Phys. Rev. Lett.* **20** 1445

[13] Sutherland B 1968 *Phys. Rev. Lett.* **20** 98

[14] Bethe H 1931 *Z. Phys.* **71** 205

[15] Qiao Y, Cao J, Yang W L, Shi K, Wang Y 2023 *Chin. Phys. B* **32** 117504

[16] Wen F K, Hao K 2023 *Chin. Phys. B* **32** 090307

[17] Liu Y X, Zhang Y B 2019 *Acta Phys. Sin.* **68** 040304

[18] Zhang X M, Cheng S, Chen Y Y 2024 *Chin. Phys. B* **33** 040203

[19] Yin X G, Yu H R, Hao Y J, Zhang Y B 2024 *Acta Phys. Sin.* **73** 020302

[20] Song Y D, Cai X M 2018 *Chin. Phys. Lett.* **35** 110301

[21] Castro-Alvaredo O A, Doyon B, Yoshimura T 2016 *Phys. Rev. X* **6** 041065

[22] Bertini B, Collura M, De Nardis J, Fagotti M 2016 *Phys. Rev. Lett.* **117** 207201

[23] Doyon B, Yoshimura T 2017 *SciPost Phys.* **2** 014

[24] Malvania N, Zhang Y, Le Y, Dubail J, Rigol M, Weiss D S 2021 *Science* **373** 1129

[25] Schemmer M, Bouchoule I, Doyon B, Dubail J 2019 *Phys. Rev. Lett.* **122** 090601

[26] De Nardis J, Doyon B, Medenjak M, Panfil M 2022 *J. Stat. Mech.* **2022** 014002

[27] Vasseur R, Karrasch C, Moore J E 2015 *Phys. Rev. Lett.* **115** 267201

[28] Liu Z Y, Yin X G, Zhang Y B, Zhang S Z, Guan X W 2026 *arXiv*:2602.22009v2 [cond-mat.quant-gas]

[29] Kubo R 1957 *J. Phys. Soc. Jpn.* **12** 570

[30] De Nardis J, Bernard D, Doyon B 2019 *SciPost Phys.* **6** 049

[31] Mestyán M, Bertini B, Piroli L, Calabrese P 2019 *Phys. Rev. B* **99** 014305

[32] Luo J J, Pu H, Guan X W 2024 *Rep. Prog. Phys.* **87** 117601

[33] Wang L R, Yu H R, Yin X G 2026 *J. Shanxi Univ. (Nat. Sci. Ed.)* **49(1)** 129–142

[34] Chandak S, Petković A, Ristivojevic Z 2026 *Phys. Rev. B* 113 195141

[35] Göhmann F, Klümper A, Kozlowski K K 2025 *Phys. Rev. Lett.* **135** 263401

[36] Okabe T 1998 *J. Phys. Soc. Jpn.* **67** 2792

[37] Günter K, Stöferle T, Moritz H, Köhl M, Esslinger T 2005 *Phys. Rev. Lett.* **95** 230401

[38] Regal C A, Ticknor C, Bohn J L, Jin D S 2003 *Phys. Rev. Lett.* **90** 053201

[39] Imambekov A, Lukyanov A A, Glazman L I, Gritsev V 2010 *Phys. Rev. Lett.* **104** 040402

[40] Jackson K G, Dale C J, Maki J, Xie K G, Olsen B A, Ahmed-Braun D J, Zhang S, Thywissen J H 2023 *Phys. Rev. X* **13** 021013

[41] Pricoupenko L 2008 *Phys. Rev. Lett.* **100** 170404

[42] Yin X G, Guan X W, Zhang Y B, Su H B, Zhang S Z 2018 *Phys. Rev. A* **98** 023605

[43] Chen X L, Liu X J, Hu H 2016 *Phys. Rev. A* **94** 033630

[44] Ilievski E, De Nardis J 2017 *Phys. Rev. Lett.* **119** 020602

[45] Carmelo J, Sacramento P 2024 *Phys. Rev. B* **110** L201108

[46] Ilievski E, De Nardis J, Medenjak M, Prosen T 2018 *Phys. Rev. Lett.* **121** 230602

[47] Doyon B, Spohn H 2017 *SciPost Phys.* **3** 039

[48] Ilievski E, De Nardis J 2017 *Phys. Rev. B* **96** 081118

[49] Guan X W, Batchelor M T, Takahashi M 2007 *Phys. Rev. A* **76** 043617

[50] Schüttelkopf P, Tajik M, Bazhan N, Cataldini F, Ji S C, Schmiedmayer J, Møller F 2026 *Science* **391** 290

[51] Sachdev S 1999 *Phys. World* **12(4)** 33

[52] Zhou Q, Ho T L 2010 *Phys. Rev. Lett.* **105** 245702